\documentclass[11pt,a4paper,oneside]{article}

\usepackage[T1]{fontenc}
\usepackage[utf8]{inputenc}
\usepackage[english]{babel}
\usepackage{lmodern}

\usepackage[
    a4paper,
    left=2.5cm,
    right=2.cm,
    top=2.5cm,
    bottom=2.5cm
]{geometry}

\usepackage{setspace}
\usepackage{microtype}
\usepackage{parskip}

\usepackage{amsmath}
\usepackage{amssymb}
\usepackage{amsfonts}
\usepackage{amsthm}
\usepackage{mathtools}
\usepackage{bm}

\usepackage{graphicx}
\usepackage{float}
\usepackage{subcaption}

\usepackage{booktabs}
\usepackage{tabularx}
\usepackage{longtable}
\usepackage{multirow}
\usepackage{array}

\usepackage[dvipsnames,table]{xcolor}

\usepackage{enumitem}

\usepackage[authoryear,round]{natbib}

\usepackage{siunitx}

\usepackage{lineno}

\usepackage{authblk}

\usepackage{hyperref}

\hypersetup{
    colorlinks=true,
    linkcolor=NavyBlue,
    citecolor=NavyBlue,
    urlcolor=MidnightBlue,
    pdftitle={Title of the Scientific Paper},
    pdfauthor={Author Names}
}

\usepackage[nameinlink,noabbrev]{cleveref}

\crefname{figure}{Figure}{Figures}
\crefname{table}{Table}{Tables}
\crefname{section}{Section}{Sections}
\crefname{equation}{Equation}{Equations}

\usepackage[
    nolists,
    nomarkers,
    figuresfirst
]{endfloat}

\AtBeginFigures{\section*{Figures}}
\AtBeginTables{\section*{Tables}}

\newcommand{\AppendixFigureSetup}[1]{%
    \addtodelayedfloat{figure}{%
        \renewcommand{\thefigure}{#1\arabic{figure}}%
        \renewcommand{\theHfigure}{appendix.#1.\arabic{figure}}%
        \setcounter{figure}{0}%
    }%
}

\newcommand{\runningtitle}{Spatial Quantile Regression for Decadal Climate Extremes}

\title{
    \textbf{Spatial Bayesian Quantile Regression for Post-Processing Decadal Climate Forecasts of Extremes\thanks{Manuscript submitted to \textit{International Journal of Climatology} and currently under review.}}
}

\author[1]{Philipp Ertz\thanks{Corresponding author: pertz@uni-bonn.de}}
\author[1]{Petra Friederichs}

\affil[1]{
    Institute of Geosciences, Meteorology Section,
    University of Bonn, Bonn, Germany.
}

\date{\today}

\begin{document}


\maketitle

\begin{center}
    \small
    \textbf{Running Title:} \runningtitle
\end{center}

\vspace{0.3cm}

\noindent
\textbf{Corresponding Author:} Philipp Ertz, Institute of Geosciences, University of Bonn, Auf dem H{\"u}gel 20, 53121, Bonn, Germany. Email: pertz@uni-bonn.de

\vspace{0.3cm}

\noindent
\textbf{Funding Information:} This research received funding from the German Ministry for Research, Technology and Space (BMFTR), under Grant Number 01LP2327F.

\vspace{0.3cm}

\noindent
\textbf{Keywords:} climate prediction; extreme events; spatio-temporal modelling; Bayesian hierarchical modelling; quantile regression

\begin{abstract}
Decadal climate prediction is a key source of near-term information for climate sensitive sectors such as agriculture and forestry. But numerical climate models drift to their own model climate. This drift introduces biases that need to be corrected with statistical post-processing to provide reliable forecasts products. Decision-makers expressed a particular demand for forecasts of climate variability and extreme events. Since the model drift for extremes may differ from the mean drift, flexible post-processing models for the full distribution of a variable, including tail properties, are necessary.
We propose a spatially adaptive Bayesian hierarchical quantile regression model for the calibration of extreme events and non-Gaussian variables. To be able to calibrate extreme quantiles, we pool data in space by modeling the coefficients as 2-dimensional Gaussian random fields. This hierarchical approach enables information sharing across grid cells and makes better use of the information from the prediction system while avoiding overfitting. Compared to independent calibration at each grid cell, the model estimation and spatial consistency are improved. 
This research is conduct within the German Government (BMFTR) funded project ‘Coming Decade’. We train the model on daily maximum temperature hindcasts from the operational decadal prediction system at the German Weather Service (DWD) against ERA5 reanalysis data. The spatial post-processing approach significantly improves the reliability of decadal forecast products, including extremes up to the 99th percentile. This contributes to better decision making for climate-sensitive stakeholders.
\end{abstract}

\modulolinenumbers[1]

\section{Introduction}

Initialized decadal climate prediction emerged around 20 years ago, with the first signs of forecast skill reported by \citet{Smith07}. It was soon recognized as a major source of near-term climate information to guide climate adaptation measures \citep{Ogallo08}. 
Climate adaptation is essential for a variety of sectors that are directly affected by the anthropogenic global warning, such as agriculture, forestry, water management, renewable energies, and disaster response.
Many of these vulnerable sectors have strategic planning horizons coinciding with the decadal time frame of 1-10 years \citep{SolarajuMurali22}.
Consequently, these sectors uniquely benefit from reliable decadal climate forecasts by improved decision making for effective adaptation measures in the near future.\\
Decadal climate prediction is currently being integrated into the operational forecasting chain \citep{Reyers19, Meehl14, Meehl21}. 
A challenge is the low predictability on decadal climate scales, which creates two major problems.
First, the large forecast uncertainty needs to be communicated.
To address this uncertainty, ensemble forecasts are used as a shorthand for probability forecasts \citep{Meehl14, Meehl21, Marotzke16, Buizza18, Smith19}. 
Second, the forecast skill is inhomogeneous across regions, scales, and variables. 
Therefore, the forecast quality has to be communicated along with the forecast to inform users about its usability \citep{Meehl14}. 
To estimate the forecast skill, verification scores are evaluated on annually initialized hindcast integrations for past decades \citep{Goddard13}.\\
Unlike climate projections, decadal climate prediction models are not solely driven by historical or future forcing pathways. 
They are also initialized with the known state of the climate system \citep[e.g.][]{Smith13,Brune20}.
However, the initialization introduces a further challenge: model drift. 
With increasing lead time, initialized Earth system models (ESM) drift away from the observed climatology back to their own model climatology. 
As the lead-time dependent bias can be larger than the predictable signal, correcting it is essential \citep{Mason11, Jolliffe11, Kharin12}.\\
Many drift correction methods have been developed. 
Simple approaches only correct the mean bias for each lead year \citep[e.g.,][]{Meehl22}. 
Other approaches match the variance of the forecast anomalies to the variance of the observed anomalies with the variance inflation method \citep[e.g.,][]{DoblasReyes05, SolarajuMurali21}. 
More complex approaches use a combination of lead-time continuous bias adjustment \citep{Gangsto13, Kruschke16} and ensemble model output statistics \citep[EMOS,][]{Gneiting05, Messner17}. 
One such approach is the Decadal Climate Forecast Recalibration Strategy \citep[DeFoReSt,][]{Pasternack18,Pasternack21} developed at the German Weather Service (DWD), that adjusts both the ensemble mean and the ensemble spread by assuming a Gaussian distribution for the variable of interest.
Such distributional models also capture the behavior at extreme levels, provided that the assumed statistical model is appropriate.\\
There are several additional issues with current decadal forecasts products. 
First, the stakeholders' needs should be taken into account \citep{BrunoSoares18, SolarajuMurali22}. 
Second, existing calibration schemes may work well for the ensemble mean and approximately normally distributed variables, but the schemes are often inflexible and show limited skill for extremes. 
And third, the bias correction schemes are applied either grid cell wise or directly on field means, whereas the model drift usually possesses a smooth spatial structure (Figure \ref{fig:SpatialDrift}). 
Therefore, the drift coefficients could be modelled in space instead of being estimated locally at each grid cell. 
Thereby, the information that is contained in the spatial dependence between grid cells is included.\\
For the first issue, we look into stakeholder requirements for active decision making.
Co-production efforts have been successful for tailoring forecast products to specific user needs \citep{SolarajuMurali19, SolarajuMurali21, Done21, Paxian22, Tsartsali23}.
However, a more general way of analyzing user needs involves direct user interaction with qualitative methods and analyzing the results with frameworks from behavioral psychology, as undertaken by \citet{Ruesenberg26}.
\citet{Ruesenberg26} report that many users lack the in-house competence for understanding probability forecasts. 
This lack of competence could create difficulties to interpret ensemble forecasts and the related uncertainties.
A possible alternative to reporting full probability distributions is reporting point forecast. 
Point forecasts are needed in many real world applications for decision making \citep{Gneiting11b}.
Therefore, we suggest to communicate decadal climate information as point forecasts.\\
The most common point forecast, the ensemble mean, is not always the most useful point forecast, neither from a theoretical perspective \citep{Gneiting11b}, nor from the user's perspective.
\citet{Ruesenberg26} found that stakeholders prefer forecasts of climate variability and extremes. 
\citet{Eade12} introduce different types of point forecasts for extremes, including threshold exceedances, extremes with respect to duration and intensity, and minima/maxima as absolute values. 
Of these forecast types, only minima and maxima provide information on the absolute change of extremes.
Additionally, as decadal climate forecasts require a skill assessment, the point forecast should be elicitable with proper scoring rules \citep{Gneiting11a}.
One forecast type fulfilling this requirement is quantiles \citep{Gneiting11b}.\\
Quantiles can play a role in climate adaptation. 
Climate adaptation usually creates a scenario in which non-action will result in very high loss in case of the occurrence of extreme events. 
But adaptation action also incurs cost.
The result is an optimization problem with an asymmetric loss function.
If the loss function is asymmetric, the optimal point forecast is a quantile prediction \citep{Gneiting11a, BenBouallegue15}.
Effective and efficient adaptation measures in this context have to be targeted to an appropriate quantile of the predictive distribution.
In this scenario, users with an asymmetric cost function can particularly benefit from calibrated quantile forecasts.\\
Several post-processing methods exist for obtaining quantile forecasts from ensemble predictions \citep{Wilks18}.
E.g., EMOS with nonhomogeneous Gaussian regression (NGR) can provide quantile forecasts by calibrating the full distribution.
However, its distributional assumption restricts the applicability to approximately normally distributed variables, such as temperature or variables that are averaged over long periods.
As averaging over long periods masks the occurrence of extreme events \citep{Befort25}, calibration of extremes has to operate on daily values. 
For daily values, the Gaussian assumption is generally not valid. 
While it is possible to specifying regression models based on different parametric distributions \citep{Thorarinsdottir10, Bentzien12, Lerch13, Scheuerer14, Messner14, Baran15, Baran16}, a general approach may be more practical for operational use.\\
As a semi-parametric method, quantile regression \citep[QR,][]{Koenker05} provides a distribution-free regression approach, which can be applied flexibly to any climate variable. 
QR has successfully be used for modelling meteorological quantities, e.g. wind \citep{Bremnes04} and precipitation \citep{Friederichs07}. 
It is easily adapted to ensemble postprocessing \citep{Wilks18}, and has been shown to possess high skill, for instance for extreme precipitation \citep{Bentzien12}.
Therefore, it can provide an effective basis for the calibration of extremes.\\
Finally, there has not been much work on the spatial dependency of the model correction statistics.
We could only find an example from seasonal climate prediction \citep{Kharin17}.
This approach applies a drift correction model on each grid cell and then smooths the coefficients in space and time. 
The required smoothing parameters are strongly dependent on the variable. 
To avoid the necessity of tuning, we propose to directly model the correction coefficients in space using a Bayesian hierarchical model (BHM) similar to \citet{Ertz25}.\\
The approach by \citet{Ertz25} constructs a BHM \citep[e.g.][]{Banerjee03, Cooley07} from an extreme value distribution by modeling the coefficients as Gaussian random fields (GRF).
The use of a BHM allows us to pool data in space and facilitates information sharing across grid cells \citep{Gelman14}.
We combine the BHM with Bayesian quantile regression \citep{Yu01} to form a spatial Bayesian quantile regression model \citep{Reich11,Lum12,Castillo23}. 
This model is applied to conditional extreme quantiles from decadal climate prediction systems to improve their calibration.\\
The remainder of this work is structured as follows. Section \ref{Sec:Data} describes the data used for model training. 
Section \ref{Sec:SpatBQR} introduces the spatial Bayesian quantile regression model. 
Section \ref{Sec:Verification} introduces the scores and metrics for verification. 
In section \ref{Sec:Results}, we present our findings in terms of skill and calibration.
Section \ref{Sec:Discussion} discusses limitations to the results. Finally, we will summarize the results in Section \ref{Sec:Conclusions}.

\section{Data}\label{Sec:Data}
\begin{figure*}[ht]
    \centering
    \includegraphics{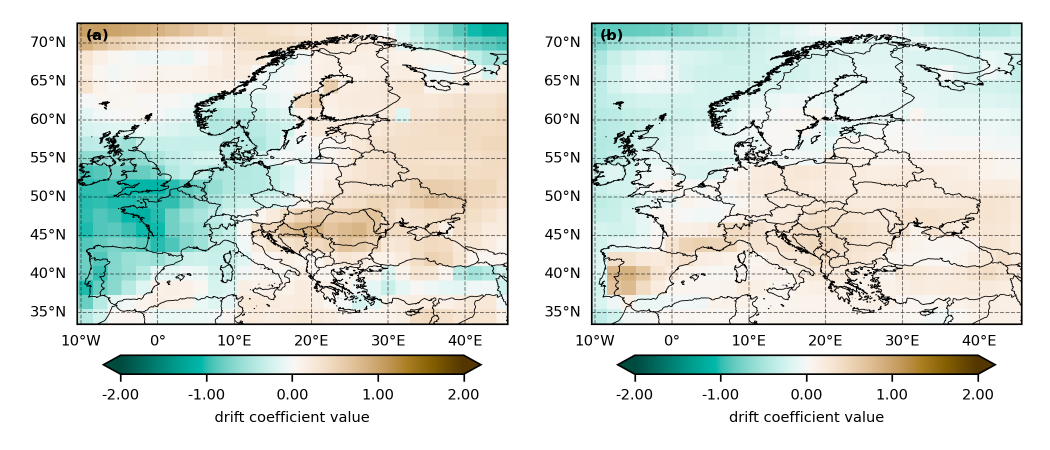}
    \caption{Mean bias coefficients between MPI-ESM-1.2-LR tasmax-hindcasts and ERA5. Results from a multiple linear regression following Eq. (\ref{Eq:DriftModelAlpha}), estimated at individual grid cells. a) coefficient field for the linear lead time effect ($a_1$). b) coefficient field for the second order lead time effect ($a_2$). }
    \label{fig:SpatialDrift}
\end{figure*}

For training the quantile model, we use DWD operational hindcasts \citep{Paxian23} for daily maximum temperature (tasmax).
The hindcasts are generated with the Max-Planck-Institute Earth System Model Version 1.2 in low resolution \citep[MPI-ESM1.2-LR,][]{Mauritsen19} following the Decadal Climate Prediction Project \citep[DCPP,][]{Boer16} framework A. 
As this work is part of the German government funded Coming Decade project, we focus the analysis on Europe. 
The analyzed region extends from 10 °W to 45 °E and from 34 °N to 72 °N, as shown in Figure \ref{fig:SpatialDrift}.
MPI-ESM1.2-LR data are on a T63 grid, providing 30x22 cells inside the region of interest.
We used ensemble hindcasts initialized from 1960--2010 and integrated for 10 years with 16 ensemble members. 
To avoid accounting for a seasonal cycle during calibration, we analyze only the month July.
Additionally, we use the land fraction (SFTLF) from MPI-ESM1.2-LR as information.\\
For verification, we use tasmax from the global ERA5 reanalysis \citep{Hersbach20}. 
To match the hindcast period, time series from 1961 to 2020 were retrieved in daily resolution for the month of July. 
ERA5 data is available on a finer 0.25°x0.25°-grid. 
The ERA5 data were conservatively remapped from the natural ERA5 grid to the hindcast grid. 
By remapping from the finer ERA5 grid to the coarser hindcast grid, we avoid down-scaling of information that is not contained in the hindcasts.

\section{Spatial Bayesian Quantile Regression Model}\label{Sec:SpatBQR}
\subsection{Bayesian quantile regression} \label{Sec:Recal:QuantileRegression}

We start the construction of the spatial Bayesian quantile regression model (SpatBQR) from a simple QR model.
The concept of QR is the construction of a linear model that does not predict the conditional mean, but a specific conditional quantile of a target variable \citep{Koenker05}. 
The linear predictor $\eta_p$ for the conditional $p$-quantile $\mathcal{Q}_\mathrm{Cal}(p|\vec x)$ is written as
\begin{equation}
    \label{Eq:QR}
    \mathcal{Q}_\mathrm{Cal}(p|\vec x) \equiv\eta_p = \vec x\cdot\vec\beta_p + \epsilon_p
\end{equation}
with quantile dependent vector of regression coefficients $\vec \beta_p$ and the vector of covariates $\vec x$.
These coefficients are estimated for each $p$-quantile separately.
The optimization with respect to the quantile of interest is achieved by using the check loss function
\begin{equation}
\label{Eq:quantileloss}
    \rho_{p}(\nu) = \nu(\tau-\mathcal{I}_{[\nu<0]}) = 
    \left\{
    \begin{array}{lr}
        \nu p, & \text{if } \nu \geq 0,\\
        \nu(p-1), & \text{if } \nu< 0.
    \end{array}
\right.
\end{equation}
The check loss function corresponds to a weighted absolute error, and is also called the asymmetric piecewise linear loss \citep{Gneiting23} or the pinball loss \citep{Gneiting11a}.\\
To enable a hierarchical expansion, we use Bayesian quantile regression \citep[BQR,][]{Yu01}.
In BQR, the quantile optimization problem is re-framed in form of a quantile-likelihood. 
The most straight-forward parametrization uses the asymmetric Laplace distribution (ALD) as error distribution. 
Optimization of the ALD-likelihood is mathematically equivalent to minimizing the quantile loss \citep{Yu01}.\\
The ALD is parametrized with the location parameter $\mu$ and the scale parameter $\varsigma$ as
\begin{equation}
    \label{Eq:ALD}
    f_p(y|\mu,\varsigma)=\frac{p(1-p)}{\varsigma}\exp\left\{-\rho_p\left(\frac{y-\mu}{\varsigma}\right)\right\},
\end{equation}
where $p$ is the target quantile and $y$ is the residual.\\
The posterior distribution of $\vec{\beta}_p$ given the data $\pi(\vec{\beta}|\vec{y})$ is defined as
\begin{equation}
    \label{Eq:BayesForQR}
    \pi(\vec{\beta}_p|\vec{y})\propto L(\vec{y}|\vec{\beta}_p)p(\vec{\beta}_p),
\end{equation}
where $p(\vec{\beta}_p)$ is the prior distribution for $\vec\beta$ and $L(\vec{y}|\vec{\beta})$ is the data likelihood. 
Written for the quantile regression with the ALD, the Likelihood function of the data $y=(y_1,\ldots,y_n)$ is
\begin{equation}
    \label{Eq:ALD_likelihood}
     L(\vec{y}|\vec{\beta}_p) = \frac{p^n(1-p)^n}{\varsigma^n}\exp\left\{-\sum_i\rho_p\left(\frac{y_i-\vec{x}^\prime_i\vec{\beta}_p}{\varsigma}\right)\right\},
\end{equation}
where the location parameter $\mu_i$ is given by the linear predictor $\eta_p$ from Eq. (\ref{Eq:QR}).

\subsection{Drift model}
\label{Sec:DriftModel}
\begin{figure}[!ht]
    \centering
    \includegraphics{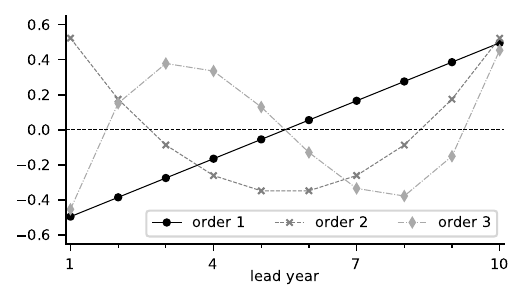}
    \caption{Orthogonal polynomials provided by the R-function \texttt{poly()} for 10 lead years.}
    \label{fig:Polynomials}
\end{figure}
The model drift depends on both the lead time $\tau$ and the initialization time $t$ \citep{Kharin12}.
The parametrization for SpatBQR builds on the polynomial approach from \citet{Kruschke16}, which was adapted by \citet{Pasternack21} for NGR. 
This approach uses an unconditional bias $\alpha_p(t,\tau)$ and a conditional bias $\beta_p(t,\tau)\hat{\mu}_\mathrm{ens}$ for the location parameter
\begin{equation}
    \label{Eq:QR_model}
    \mu_\mathrm{ALD}\equiv\mathcal{Q}_\mathrm{Cal}(p, t,\tau) = \alpha_\mathrm{p}(t,\tau) + \beta_\mathrm{p}(t,\tau) \hat{\mu}_\mathrm{ens} + \epsilon_p,
\end{equation}
where $\hat{\mu}_\mathrm{ens}$ is the ensemble mean hindcast.
The original approach uses a linear dependency on the initialization year and a third order polynomial for the dependency on the lead year.
However, \citet{Fuckar14} discuss that the dependency of the drift on the initialization is rather a dependency on the initialization state than on the initialization year. 
Hence, the dependency on the initialization year is theoretically not explained by a linear trend.
Increasing the polynomial degree in $t$ increases the number of unknown coefficients in SpatBQR.
Therefore, we follow an approach discussed by \citet{Sansom16} and remove any explicit start year dependency. 
Instead we train the statistical model on a shorter time window close to the calibrated year to account for the non-stationarity of the model drift.
As shown in Appendix \ref{A:DriftTrendModel}, removing the start year predictor also benefits the coefficient estimation greatly, leading to a significant increase in prediction skill.
The drift parameterization therefore reduces to
\begin{align}
    \label{Eq:DriftModelAlpha}
    \alpha_p(t,\tau)&\equiv\alpha_p(\tau) = \sum_{l=0}^{3}a^p_lP_l(\tau),\\
    \label{Eq:DriftModelBeta}
    \beta_p(t,\tau)&\equiv\beta_p(\tau) = \sum_{m=0}^{3}b^p_mP_m(\tau),
\end{align}
with orthogonal polynomials $P_l(\tau)$ of degree $l$.
For the drift polynomials, we follow \citet{Pasternack21} using the R-function \verb|poly()|, shown in Fig. \ref{fig:Polynomials}.

\subsection{Spatial model}
\label{Sec:spatBQR:Model}
For the spatial model, we adapt the postprocessing approach from \citet{Ertz25}, who use a BHM with spatially adaptive regression coefficients.
In a BHM, information is pooled across grid cells to improve the model estimation even at locations with sparse data. 
In the decadal prediction context, sparse data is one of the key challenges, as the number of possible independent hindcast integrations is small \citep{VanSchaeybroeck18}.
This data sparsity also limits the usefulness of neural network approaches, e.g, the ones proposed by \citet{Rasp18}, \citet{Bremnes20} and \citet{Pic24}.
Therefore, a BHM provides a unique opportunity to overcome this data sparsity through spatial pooling.
For a basic introduction into Bayesian hierarchical modelling, see \citet{Banerjee03} or \citet{Gelman14}.\\
The QR-model from Eq. (\ref{Eq:QR_model}) is expanded in three ways to include spatial variability and adaptiveness. 
First, we use an offset by the climatological quantile $\hat{\mathcal{Q}}_y(p,\vec{r})$ at each grid cell to filter out the mean spatial variability.
Second, we include spatial covariates to account for additional spatial variability patterns $\vec x$, e.g. the latitude or the land mask.
The coefficients for the spatial coefficients are referred to as $\vec{\gamma}_p$. 
Combining these two additions, the quantile model reads
\begin{equation}
    \label{Eq:offset}
    \mathcal{Q}_{\mathrm{Cal}}(p,t,\tau) = \alpha_\mathrm{p}(\tau) + \beta_\mathrm{p}(\tau)\hat\mu_\mathrm{ens}(t,\tau) + \vec{\gamma}_\mathrm{p}\vec{x} + \hat{\mathcal{Q}}_{\mathrm{obs}}(p,\tau) + \epsilon_p.
\end{equation}
Third, the spatial variability of the model parameters is included by using 2-dimensional Gaussian random fields \citep[GRF,][]{Cressie93,Stein99} similar to \citet{Castillo23}.
These GRFs have a mean of 0 so that they represent local corrections to a spatial mean coefficient.
Due to the spatial quantile intercept $\hat{\mathcal{Q}}_y(p,\vec{r})$ and the spatially variable predictors, modelling the intercept of the quantile regression as a GRF provided little added value in preliminary tests. 
Therefore, we use only one GRF as a spatial correction for the linear lead time effect $a_p^1$ as introduced in (\ref{Eq:DriftModelAlpha}).
This field is referred to as $Z_\mathrm{a_1}(\vec{r})$.\\
The spatial dependency of $Z_\mathrm{a_1}(\vec{r})$ is modelled with an isotropic covariance function depending only on the true distance between two locations, i.e. the great-circle distance. 
The exponential covariance function 
\begin{equation}
    \label{Eq:ExponentialCovariane}
    C(d|\sigma^2,l) = \sigma^2\cdot\exp\left( -\frac{d}{l}\right),
\end{equation}
for distance $d$, process variance $\sigma^2$ and length scale $l$ provides a convenient model, as it is positive definite on the sphere together with the great circle distance \citep{Gneiting13,Jeong15,Guinness16}. 
It is equal to the Mat\'ern covariance function with smoothness $\nu=0.5$, meaning that the covariance function is quite rough \citep{Rasmussen08,Gneiting10}. 
To stabilize the GRF estimation, we therefore apply a nugget variance $\eta^2$.\\
Joining all parts of SpatBQR, including fixed effects, covariates and random effects, we can write the ALD-parameters as
\begin{equation}
    \label{EQ:ALD_loc}
    \mu_{\mathrm{ALD}}(t,\tau,\vec{r}) = \alpha_\mathrm{p}(\tau) + Z_\mathrm{a_1}(\vec{r})\tau +
    \beta_\mathrm{p}(\tau)\hat{\mu}_{\mathrm{ens}}(t,\tau,\vec r) + \vec{\gamma}_p\cdot\vec{x}(\vec r) + \hat{\mathcal{Q}}_{\mathrm{obs}}(p,\vec{r}) 
\end{equation}
and
\begin{equation}
    \label{Eq:ALD_scale}
    \log\varsigma(\vec{r}) =\varsigma_0.
\end{equation}
The scale $\varsigma_\mathrm{ALD}$ is modelled constant in space, as it does not affect the quantile point forecasts.
However, as discussed by \citet{Lum12}, it strongly depends on the calibrated quantile $p$. 
Therefore it is inferred it from the data instead of prescribing a fixed value.
\begin{table}[ht]
    \caption{Notations used for model formulation.}
    \label{tab:ParamNotation}
    \centering
    \begin{tabular}{ll}\toprule
    Notation & Explanation \\
    \midrule
    $\hat{\mu}_\mathrm{ens}$  & ensemble mean\\
    $\vec x(\vec r)$ & spatial covariates\\
    $\mathcal{Q}_\mathrm{Cal}(p,t,\tau)$ & calibrated quantile forecast\\
    $\hat{\mathcal{Q}}_{\mathrm{obs}}(p,\vec r)$ & observed climatological quantile\\
    $\mu_\mathrm{ALD}, \varsigma_\mathrm{ALD}$ & ALD location and scale \\
    $\varsigma_0$ & logarithm of the ALD scale\\
    $\alpha_p(\tau)$ & quantile-specific unconditional bias\\
    $\beta_p(\tau)$ & quantile-specific conditional bias coefficient\\
    $\vec\gamma_p$ & quantile-specific coefficients for spatial covariates\\
    $a_{p,i}, i=0\ldots,3$ & drift model coefficients for the unconditional bias\\
    $b_{p,i}, i=0,\ldots,3$ & drift model coefficients for the conditional bias\\
    $c_{p,i},i=1,2$ & (single) coefficients for spatial covariates\\
    $Z_{a_1}(\vec r)$ & GRF for the linear lead time effect\\
    $\sigma^2,l$  & variance and length scale of the GRF covariance model\\
    $\eta^2$ & nugget variance of the GRF\\
    $t$ & hindcast initialization year\\
    $\tau$ & hindcast lead year\\
    \bottomrule
    \end{tabular}
\end{table}

\subsection{Model training}
\label{Sec:SpatBQR:Technical}

\subsubsection{Training and verification data}
\label{Sec:Methods:CrossValidation}

\begin{figure*}[!t]
    \centering
    \includegraphics{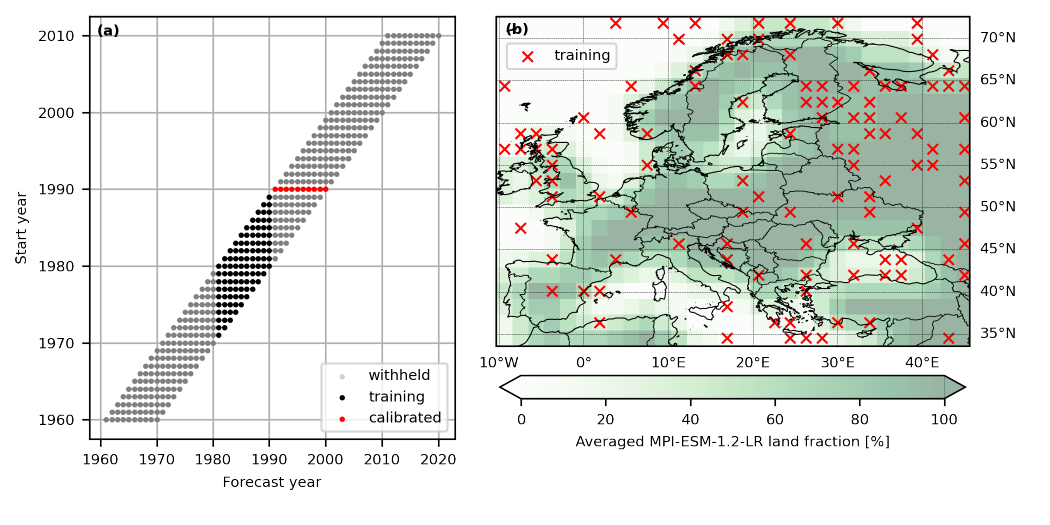}
    \caption{Training data selection in time and space. a) Out-of-sample running window approach for model training. This visualization uses the initialization year 1990 as example. Gray years are discarded, black years are used as training data and red years are used as verification data for model evaluation. b) Subset of grid cells used for training. The heatmap shows the land fraction in MPI-ESM-1.2-LR, averaged over a nine-grid-cell-neighborhood.}
    \label{fig:CVscheme}
\end{figure*}

We partition the data set in space and in time for model training to assess the spatial interpolation and the out-of-sample predictive performance. 
In space, the model is trained on a random subset of 110 grid cells, and then evaluated on all 660 grid cells. 
The distribution of the 110 used training grid cells is shown in Fig. \ref{fig:CVscheme}b.
In time, we apply an out-of-sample approach to evaluate only data that the model has not seen during training. 
This represents the real forecasting scenario, as future observations are unknown, so that we assess the true benefit of using SpatBQR over the available climatological information.
We use a 10-year running window of training data, as illustrated in Fig. \ref{fig:CVscheme}a. 
As the first DWD hindcast is initialized in 1960, the first calibrated hindcast is initialized in 1970.
SpatBQR for 1970 is trained on the hindcasts initialized over the period 1960-1969. 
Each hindcasts used for training is truncated at the year 1970 to not include any verification data. 
For the next hindcast from 1971, the training window is shifted by one year.
As a caveat, this scheme leads to an uneven amount of data from each year for the first 10 calibrated hindcasts.
The first hindcast calibrated with a complete training data set is the one initialized in 1980.

\subsubsection{Data pre-processing}
\label{Sec:DataPreprocessing}
Before model training, we performed additional three pre-processing steps.
First, the raw model forecast and ERA5 reanalysis data enter the model training as anomalies.
These anomalies are calculated with respect to the climatological mean at each grid cell, using the climatology of the prediction system for the forecast anomalies and the climatology of ERA5 for the verification anomalies.
This procedure removes the mean model bias from the data \citep[e.g.][]{Meehl22}.
As the long term climatology might contain future observations, we restrict the climatological reference period to the training data, to keep forecasts strictly out-of-sample.\\
Second, the ensemble mean predictor is pooled over one month.
As \citet{Befort25} discuss, it may not be of interest to know whether the coming multi-year period will be extreme, but rather what is the occurrence rate of extreme events in this period.
Hence, we pool daily ensemble forecasts over the entire month of July to assess the full monthly forecast distribution. 
SpatBQR is trained on daily hindcast-ERA5-pairs with each daily hindcast representing the corresponding monthly quantile. 
This is done by repeating the estimated monthly quantile for each day of the month and comparing the monthly quantile to the complete verification sample. 
In this setting, the quantile likelihood is maximized, if the predicted monthly quantile is on average over the whole data set closest to the target quantile of the verification sample.
In this way, it is possible to infer quantiles that would not be estimable from a sample size of one month.\\
Finally, the spatial predictors are standardized in units of standard deviations from their mean.
We used the latitude and the land-fraction as spatial predictors. 
Because the investigated domain shows an average increase with land fraction to the East, the longitude provides very similar information as the land fraction.
As the land fraction is the more informative predictor, we discarded the longitude.
As the land fraction $f_\mathrm{L}$ (SFTLF) from MPI-ESM1.2-LR contains binary (0 or 100\%) values, the field was smoothed over the a 9 grid-cell neighborhood. 
This way, the predictor contains information about the closeness to a coastline, as shown in Fig. \ref{fig:CVscheme}b.

\subsubsection{Priors and sampler initialization}

We use MCMC for model estimation as suggested for Bayesian QR by \citet{Yu01}.
Inference is performed with Stan \citep{Carpenter17} using a No-U-Turn Sampler \citep{Hoffman14}. 
\citet{Kleiber11} found that the model estimation and forecast from spatiotemporal post-processing models does not need to be fully Bayesian to have high skill for point forecasts. 
Accordingly, we tested the effect of the posterior sample size on the quantile skill.
The skill remained largely unchanged, even for sample sizes as small as $N=50$. 
In order to be stable for all quantiles and training iterations, we chose $N=300$ and discarded the first $200$ iterations as warm up.\\
The prior distributions on the model parameters is prescribed as follows.
We use normal priors for all regression coefficients (i.e., $\alpha_\mathrm{p}^i,\beta_\mathrm{p}^i, \gamma_\mathrm{p}^i$) with a mean of 0 mean and fixed variance of 2. 
This prior variance is small compared to the variance found from individual grid cell fits. 
This narrow prior was selected in order to draw the effects closer to 0 unless the fitting algorithm detects a significant contribution by the controlled covariate.
The covariance parameters of the GRF, i.e. the process variance $\sigma_{a_1}$ and length scale $l_{a_1}$, are positive definite. 
Therefore, we use Gamma priors. 
Previous tests by fitting GRFs to local grid cell estimates found $\sigma_{a_1}$ to be around 1 and the $l_{a_1}$ to be around 200km. 
Therefore, the priors  were set to $\sigma_{a_1}\sim\Gamma(5,5)$ and $l_{a_1}\sim\Gamma(200,1.05)$. 
The nugget effects $\eta^2_{a_1}$ are assigned a half standard normal prior. All parameters are initialized at 0, except for the process variance $\sigma_{a_1}$, which is initialized at 1, and correlation lengths $l_{a_1}$, which is initialized at 200 km.

\subsection{Predicting from SpatBQR}
\label{Sec:SpatBQR:Prediction}
As quantile point forecasts, we report the posterior ALD location $\mu_\mathrm{ALD}$. 
$\mu_\mathrm{ALD}$ is obtained by evaluating the regression equation (\ref{EQ:ALD_loc}) for every draw from the posterior sample. 
Thereby, we create a posterior sample for the conditional target quantile.
We then use the posterior mean as reported quantile point forecast.
However, for unseen locations, it is necessary to interpolate the spatial process $Z_\mathrm{a_1}(\vec{r})$ in space.
Similar to \citet{Ertz25}, this spatial interpolation is achieved via kriging \citep{Stein99, Cressie93}. 
The details of the interpolation strategy are outlined in Appendix \ref{A:Kriging}.

\section{Verification}
\label{Sec:Verification}

\subsection{Assessing skill and calibration}

To assess model skill and calibration, the SpatBQR forecasts is compared against reference models.
The quantile score \citep[QS,][]{Koenker99, Friederichs07,Bentzien14} serves as an appropriate scoring rule, as it is consistent for quantile forecasts \citep{Gneiting07,Gneiting11b}. 
QS is based on the check-loss function $\rho_p$ given in Eq. (\ref{Eq:quantileloss}).
The score for quantile forecasts $\hat{q}_{\mathrm{p},i}$ and observations $y_i$ is obtained by summing
\begin{equation}
\label{Eq:QS}
    \operatorname{QS} = \frac{1}{N} \sum_{i=1}^N \rho_{p}(\mathrm{y}_i-\hat{q}_{\tau,i}).
\end{equation}
From a proper scoring rule it is possible to obtain a skill score to directly compare different forecasts methods to each other. 
The skill score is in general obtained by \citep{Wilks19}
\begin{equation*}
    \operatorname{QSS} = \frac{\operatorname{QS} - \operatorname{QS}_\mathrm{ref}}{\operatorname{QS}_\mathrm{perf}- \operatorname{QS}_\mathrm{ref}}.
\end{equation*}
In case of the positive oriented QS with perfect score 0, the skill score is obtained as 
\begin{equation}
\label{Eq:SS}
    \operatorname{QSS} = 1- \frac{\operatorname{QS}}{\operatorname{QS}_\mathrm{ref}}.
\end{equation}

\subsection{Reference models}
\label{Sec:ReferenceModels}
We use different reference models for comparison.
First, we compare the calibration system against the uncalibrated DWD hindcast, hereafter called RAW.
The quantiles for RAW are estimated from the empirical distribution of ensemble forecasts without post-processing. 
As for SpatBQR, we focus on monthly quantiles of daily data. 
Therefore, all ensemble forecasts in one month are pooled together, before quantile calculation. 
Thus, the sample size increases to $31 \times 16 = 496$ members.\\
The second reference model is the climatological forecast CLIM. 
Usually, the long-term climatology is used to rank the system with respect to our current knowledge of the climate state.
The long-term climatology carries knowledge about future observations, which we try to predict.
Therefore, the quantile estimation for CLIM is restricted to the empirical distribution of the training data.
Thereby, we evaluate whether a user should rather trust a post-processed decadal forecast or the known climatology at the time of prediction.
This provides a useful assessment of the added value of the decadal forecast in the actual prediction scenario and can be generalized to future forecasts.\\
The last reference model is a univariate Bayesian quantile regression model UnivBQR.
UnivBQR consists of the quantile model from Eq. (\ref{Eq:QR_model}) applied individually at each grid cell.
Different from SpatBQR, UnivBQR is not interpolated in space.
Therefore, it represents QR approach without any spatial dependency and allows to directly assess the benefit of the spatial pooling. 
Table \ref{tab:ReferenceModels} gives an overview over the used reference models and their quantile estimation methods.

\begin{table}[ht]
    \centering
    \caption{Overview of used reference models with explanation and quantile estimation method. For sample quantiles, we use method 7 from \citet{Hyndman96}.}\label{tab:ReferenceModels}
    \begin{tabular}{@{\extracolsep\fill}lll@{}}
    \toprule
    Model & Description/Reference & Quantile forecast method\\
    \midrule
    RAW & raw model output from MPI-ESM1.2-LR & sample quantile\\
    CLIM & climatological quantile of training data & sample quantile\\
    UnivBQR & local Bayesian QR, Eq. (\ref{Eq:QR_model}) & direct quantile model\\
    \bottomrule
    \end{tabular}
\end{table}

\section{Results}
\label{Sec:Results}
\subsection{Model estimation}
\label{Sec:Results:ModelDiagnostics}

\begin{figure}[!t]
    \centering
    \includegraphics{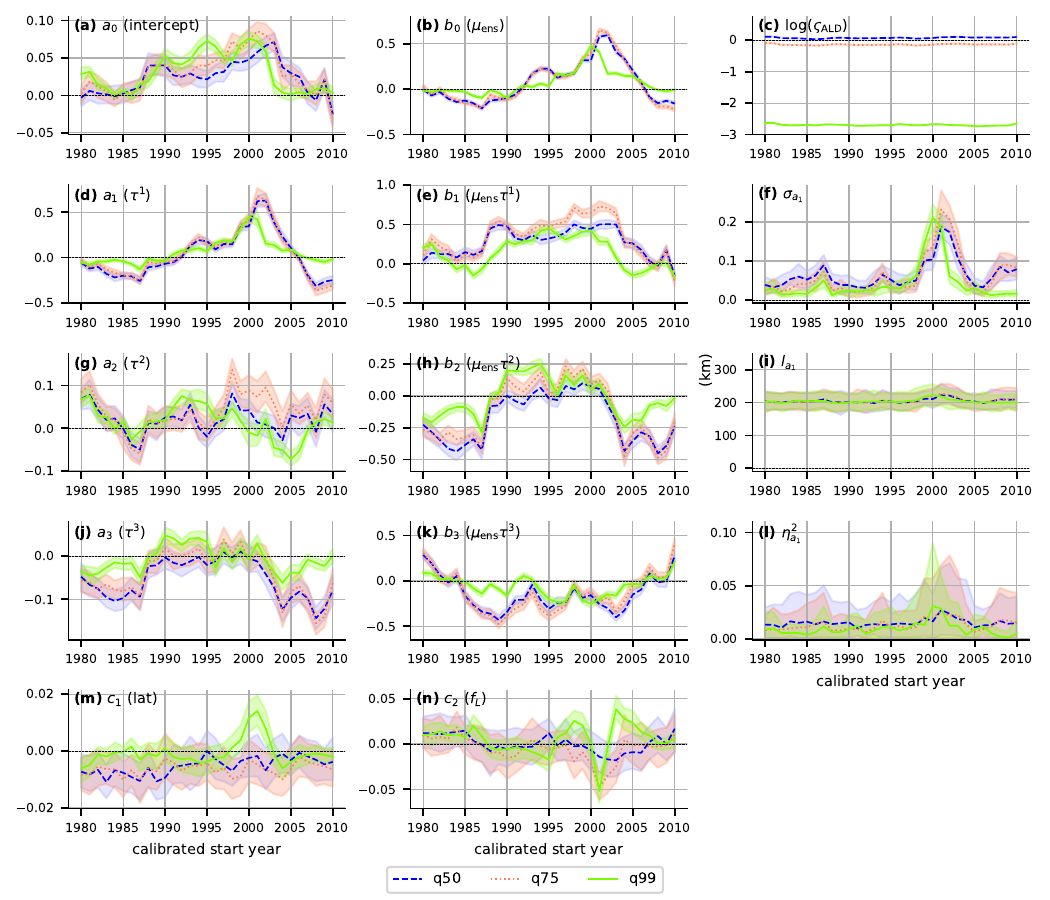}
    \caption{Parameter estimates by post-processed initialization year. The shaded area indicates the 99\% confidence interval evaluated from the posterior samples.}
    \label{fig:ParamFit}
\end{figure}
We start the analysis with the model estimation.
The sampler converges inside the prescribed 200 warm up iterations for all investigated quantiles.
The posterior estimation results are shown in Fig. \ref{fig:ParamFit}.
The three lines represent the different quantiles $p=(0.5, 0.75, 0.99)$.
Only $\varsigma_0$ strongly depends on the quantile, while most parameters cover similar value ranges for all quantiles.
But the parameter estimates strongly depend on the 10-year training window.\\
Fig. \ref{fig:ParamFit}a shows the posterior distributions for $a_0$, i.e. the intercept, as a function of calibrated hindcast from 1980 to 2010.
The intercept starts around 0, increases in the late 1980s and remains high until the early 2000s, where it suddenly decreases.
The curves for $p=0.5$ and $p=0.75$ follow a similar pattern, whereas the curve for the extreme quantile $p=0.99$ deviates more strongly, pointing to a slightly different bahavior.\\
The posterior estimates of ensemble mean effect $b_0$ (Fig. \ref{fig:ParamFit}b) show a number of distinct peaks.
The first peak, a local minimum, is found at 1987. 
A second peak for $p=0.5$ and $p=0.75$ appears around 1994.
The third and largest peak is found around the year 2001.
All three quantile curves then rapidly decrease into the 2000s.
The same peaks are found for several other parameters, especially the linear lead time effect, $a_1$ (Fig. \ref{fig:ParamFit}d), which looks almost identical.
The largest peak from around 2000 can also be identified in the process variance $\sigma_{a_1}$ (Fig. \ref{fig:ParamFit}f) and the nugget effect $\eta^2_{a_1}$ (Fig. \ref{fig:ParamFit}i), and from the curve corresponding to $p=0.99$ for the latitude effect $c_1$.\\
The strong dependency between linear lead year effect $a_1$ and the ensemble mean effect $b_0$ arises from the drift in DWD hindcasts, that show a negative trend with lead time.
Therefore, the two variables carry a similar information content.
Additionally, all three peaks are related to higher absolute parameter values.
This points to a better estimation from the data, which is supported $\sigma_{a_1}$ and $\eta^2_{a_1}$.
If $\sigma_{a_1}$ is small, the GRF becomes an almost constant field.
Higher values of $\sigma_{a_1}$ combined with the slight increase of $l_{a_1}$ during the peaks indicate a better estimation of the spatial process $Z_{a_1}(\vec r)$.
Outside the peaks, $l_{a_1}$ is estimated exactly at its prior distribution.\\
The higher order coefficients $a_2$, $a_3$, and the interaction coefficients with $\mu_\mathrm{ens}$ also appear related. 
Their development with initialization year resembles that of the intercept, with a kink around the year 1987 and a period of higher values between the late 1980s and the 2000s.
The kink in year 1987 occurs simultaneously to the first peak in $b_0$, which suggests that the two features have the same origin.
$a_2$ and $b_3$ show a weaker similarity to the other coefficients.
Finally, $c_2$ ($f_L$-effect) does not seem to be related to any of the other coefficients.
However, around the year 2000, it jumps in between initialization years, which could be related to the peak in $b_0$.\\
The strongest of the peaks from Fig. \ref{fig:ParamFit}b,d and f around the year 2000 could be explained by a higher degree of predictability in the 1990s.
During these years, the ensemble predictor from the raw hindcast appears significantly more informative than throughout the rest of the time series.
This higher predictability over Europe for the 1990s has been reported earlier and is related to a consistent warming of the subpolar North Atlantic, that also affects surface temperature over Northwestern Europe and other variables \citep[e.g.][]{Robson13}.
This higher predictability leads to a more successful estimation of several components in SpatBQR. 
Most importantly, the process variance $\sigma$ shows the largest values during this period.
Therefore the peak around the start year 2000 is the period in which the GRF contributes most to the quantile forecasts from SpatBQR.

\subsection{Relative performance of models of different complexity}
\label{Sec:Results:ModelParts}

\begin{table}[t]
    \centering
    \caption{Reference models of increasing complexity.}
    \begin{tabular}{@{\extracolsep\fill}lll@{}}
    \toprule
    Name & Description & Model for $\mu_{i,\mathrm{ALD}}(t,\tau,\vec{r})$ \\
    \midrule
    Offset & local climatological quantile offset & $\hat{\mathcal{Q}}_{i,\mathrm{obs}}(p,\vec{r})$\\
    UnivBQR & gridcell wise univariate BQR & $\alpha_\mathrm{p}(\tau) + \beta_\mathrm{p}(\tau)\hat{\mu}_{i,\mathrm{ens}} + \hat{\mathcal{Q}}_{i,\mathrm{obs}}(p,\vec{r})$\\
    Pooled BQR & SpatBQR without GRF & $\alpha_\mathrm{p}(\tau) + \beta_\mathrm{p}(\tau)\hat{\mu}_{i,\mathrm{ens}} + \vec{\beta}_p^s\vec{x}_i + \hat{\mathcal{Q}}_{i,\mathrm{obs}}(p,\vec{r})$ \\
    SpatBQR-stat & purely statistical SpatBQR & $\alpha_\mathrm{p}(\tau) + Z_\mathrm{a_1}(\vec{r})\tau + \vec{\beta}_p^s\vec{x}_i + \hat{\mathcal{Q}}_{i,\mathrm{obs}}(p,\vec{r})$\\
    SpatBQR-full & full SpatBQR implementation & s. Eq. (\ref{EQ:ALD_loc})\\
    \bottomrule
    \end{tabular}
    \label{tab:ModelParts}
\end{table}

\begin{figure}[ht]
    \centering
    \includegraphics{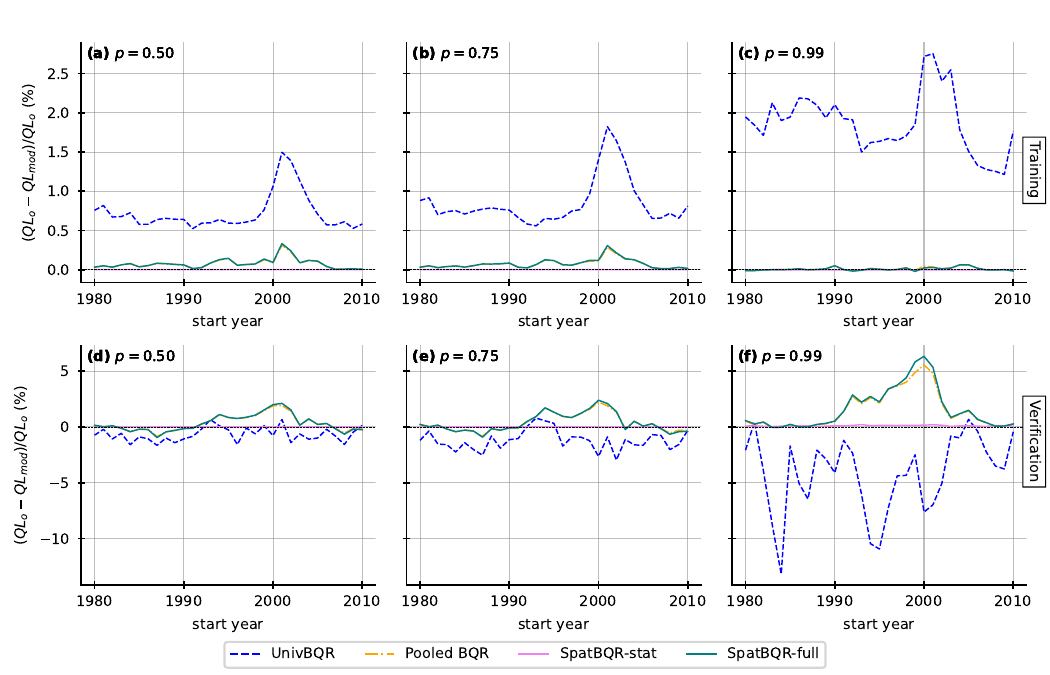}
    \caption{Relative improvement of the quantile loss (QL) in \% compared to the climatological quantile. The QL is evaluated on both the training data (a--c) and the verification data (d--f) and for the three quantiles $p=0.5$ (a and d), $p=0.75$ (b and e) and $p=0.99$ (c and f). Positive values imply a reduction of the quantile loss compared to the quantile offset and negative values an increase of the quantile loss. }
    \label{fig:ModelParts}
\end{figure}
In the following, we assess the contribution of the different model parts.
For this investigation, we estimate models of different complexity (Table  \ref{tab:ModelParts}) and train these models for all initialization years (Fig. \ref{fig:CVscheme}a). 
For each initialization year, the achieved quantile loss (QL, Eq. (\ref{Eq:quantileloss})) is evaluated on both training data (black dots in Fig. \ref{fig:CVscheme}a) and the out-of-sample verification data (red dots).
Using the quantile offset alone already accounts for a large part of the overall reduction in quantile loss. 
Therefore, Fig. \ref{fig:ModelParts} only shows the relative QL reduction that is achieved by the other models with respect to the quantile offset model.
In the analysis we focus on the peak from 1990-2005 discussed in Sec. \ref{Sec:Results:ModelDiagnostics}, which has the largest QL differences.\\
The added value of the spatial pooling over the local approach is assessed by comparing \mbox{UnivBQR} and Pooled BQR.
UnivBQR shows the largest QL reduction on the training data, but an QL increase on the verification data.
This is a clear overfit to the training data.
In contrast, Pooled BQR and SpatBQR-full mostly avoid overfitting and show a similar performance during training and verification.
The overfitting in UnivBQR is a strong argument in favor of spatial pooling rather than local calibration approaches.\\
Including spatial adaptivity also benefits the predictive performance, as seen by comparing Pooled BQR and SpatBQR-full.
Both models show only relevant performance differences during the predictability peak. 
The added skill of SpatBQR on the verification data has to come from the spatial adaptivity.
Therefore, the stronger estimation of the GRF in periods with a higher predictability has an additional positive effect for the predictive performance of the calibration.\\
Finally, the impact of the ensemble mean predictor in SpatBQR is visible from comparing SpatBQR-full and SpatBQR-stat.
SpatBQR-stat is a purely statistical version of SpatBQR, where the ensemble predictor is removed.
Both models perform very similar, but the peak from 1990--2005 is entirely missing in SpatBQR-stat. 
Hence, the a large part of the skill is contained in the ensemble predictor underscoring its important role for the performance of SpatBQR.

\subsection{Spatial drift model}
\label{Sec:Results:SpatialDrift}
\begin{figure}[ht]
    \centering
    \includegraphics{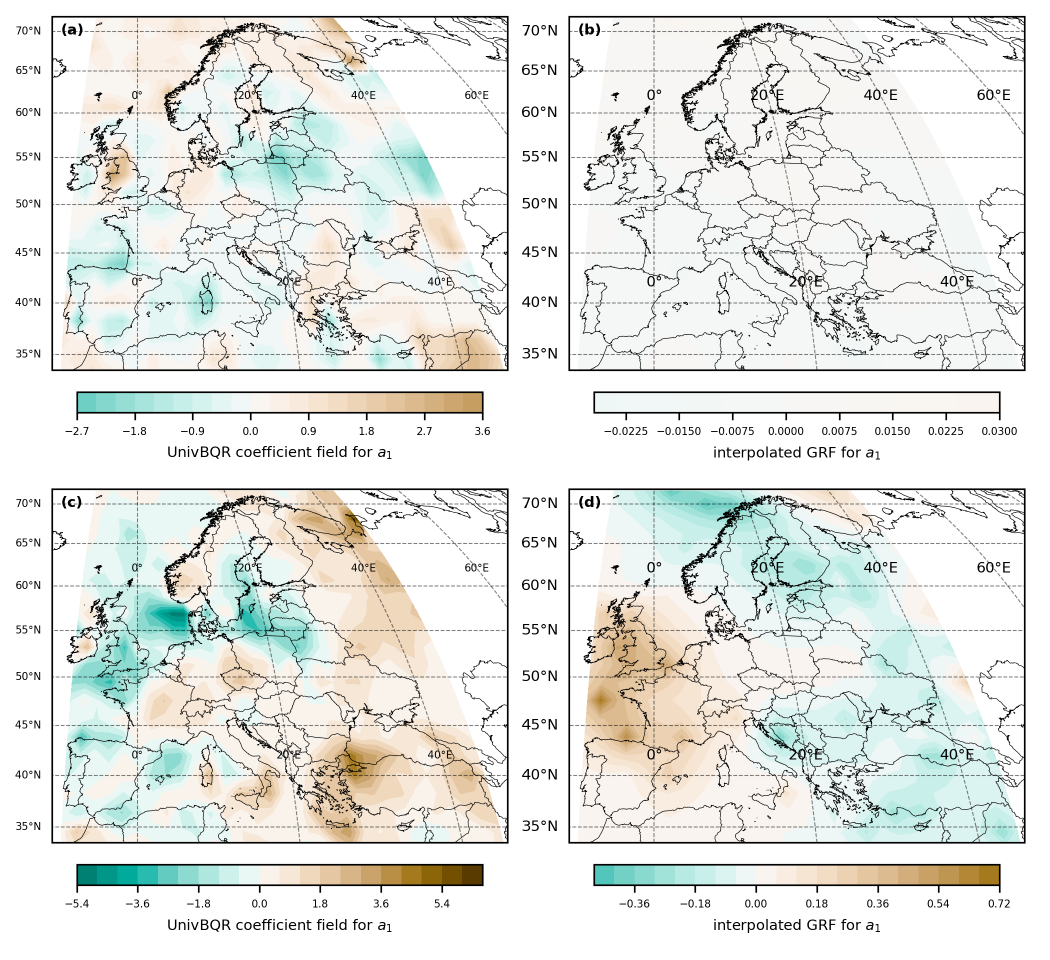}
    \caption{Estimated spatial fields for $a_1$ (linear lead time effect) from UnivBQR (a and c) and SpatBQR (b and d). Parameter fields are shown for $p=0.99$ for calibrated initialization years 1980 (a and b) and 2000 (c and d).}
    \label{fig:DriftField}
\end{figure}
As the spatial adaptivity improves the predictive performance, we investigated the spatial structure of the linear lead year effect in UnivBQR and SpatBQR. 
The resulting fields are shown in Fig. \ref{fig:DriftField} for $p=0.99$.
The start year 1980 (Fig. \ref{fig:DriftField}a and b) is outside the skill peak (Sect. \ref{Sec:Results:ModelDiagnostics} and \ref{Sec:Results:ModelParts}), and the year 2000 (Fig. \ref{fig:DriftField}c and d) lies inside.\\
The spatial structure of the $a_1$-coefficient in UnivBQR looks smooth and interpretable (Fig. \ref{fig:DriftField}ac).
Over some areas, the coefficients field even follows the topography.
However, none of this spatial structure is visible in the GRF from SpatBQR (Fig. \ref{fig:DriftField}bd).
As discussed in Sect. \ref{Sec:Results:ModelParts}, UnivBQR almost consistently presents an overfit to the training data.
Consequently, the smooth spatial structure is very likely an artifact.
In other words, there is no significant spatial drift information available from the data in 1980, as correctly shown in SpatBQR.\\
In the year 2000, during the skill peak, the situation looks similar, but there are some recognizable spatial structures in \mbox{SpatBQR}.
Although the GRF values remain small, they are about one order of magnitude larger than in 1980.
Visible spatial features include, e.g., a maximum over the British isles and the Barents sea.
Apparently this small spatial adaptivity is enough to outperform a constant field for $a_1$ without presenting an overfit.
Interestingly, the obtained spatial patterns from UnivBQR (Fig. \ref{fig:DriftField}c) and SpatBQR (Fig. \ref{fig:DriftField}d) look nothing alike.
This reiterates strong overfit in UnivBQR, while the considerably weaker structure in SpatBQR presents a signal.

\subsection{Predictive performance}
\label{Sec:Results:Skill}
\begin{figure}[ht]
    \centering
    \includegraphics{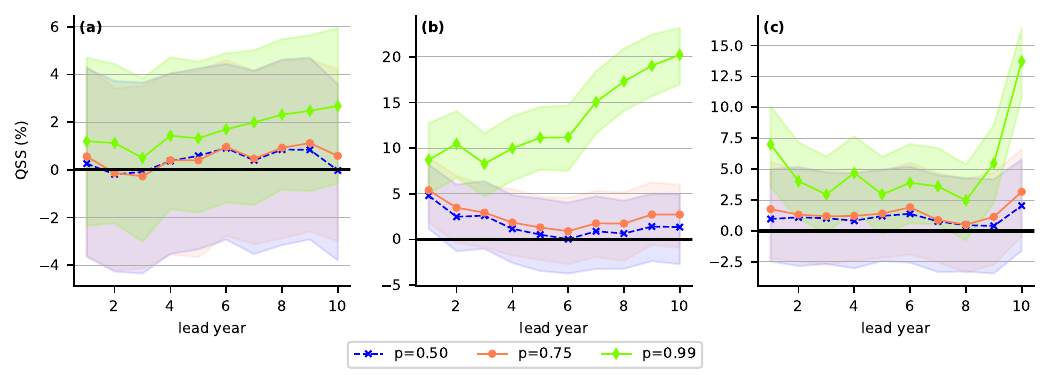}
    \caption{Spatial mean quantile skill score (QSS) of SpatBQR by lead year against a) CLIM, b) RAW,  and c) UnivBQR. The shaded area covers the 90\% confidence interval based on 1000 bootstrap resamples.}
    \label{fig:QSSlead}
\end{figure}

\begin{figure}[!ht]
    \centering
    \includegraphics{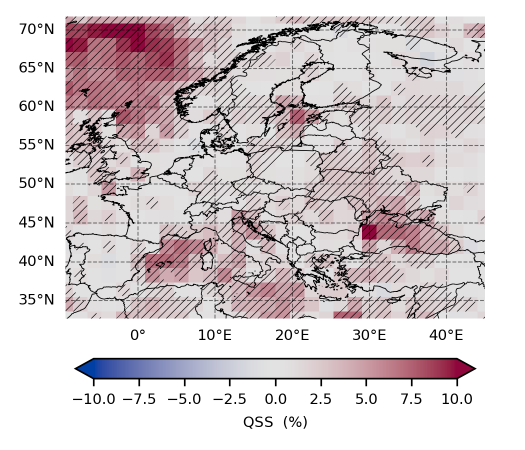}
    \caption{Spatial distribution of the quantile skill score (QSS= of SpatBQR against CLIM for $p=0.99$. Shaded areas indicate significance based on $250$ bootstrap resamples and a significance level of $\alpha=0.05$.
    }
    \label{fig:QSS99Map}
\end{figure}

\begin{figure}[ht]
    \centering
    \includegraphics{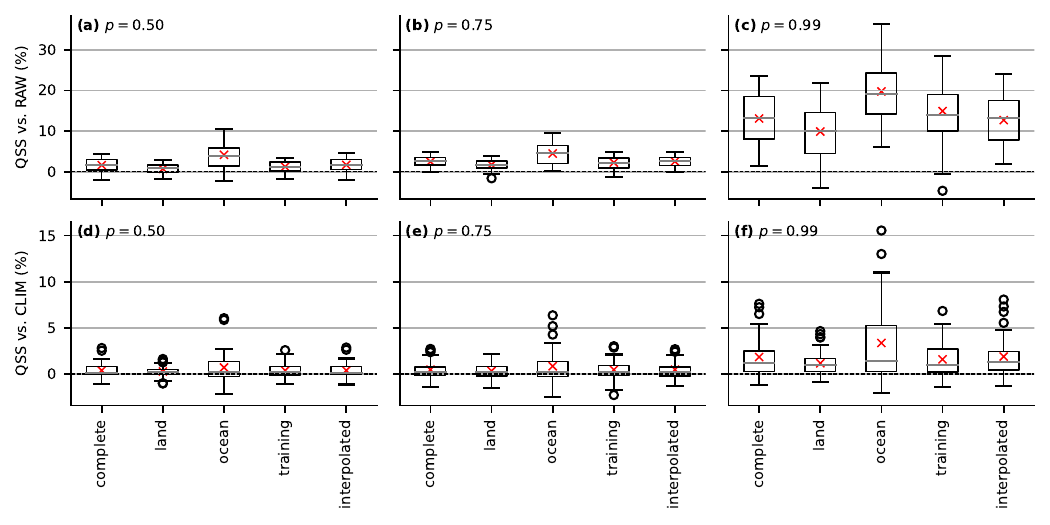}
    \caption{Spatial mean quantile skill score (QSS) for different subsets of grid cells. a) - c) show the skill against the RAW and d)--f) show the skill against CLIM. The boxplots contain the 41 individual scores for the annual calibrated experiments from 1970--2010. The temporal mean score is marked in red. }
    \label{fig:QSSsubsets}
\end{figure}
In the following, we compare the predictive performance of SpatBQR to RAW, CLIM and UnivBQR (Tab. \ref{tab:ReferenceModels}).
As performance measure, we use QS from Eq. (\ref{Eq:QS}) and QSS from Eq. (\ref{Eq:SS}).
The analysis is conducted for $p=(0.5, 0.75, 0.99)$. 
Figure \ref{fig:QSSlead} gives an overview of the spatially aggregated QSS for SpatBQR.
SpatBQR outperforms CLIM by 1-3\% (Fig. \ref{fig:QSSlead}a) and RAW by 10 - 20\% (Fig. \ref{fig:QSSlead}b).
The low skill against CLIM is expected due to the low predictability of the decadal climate variability.
More importantly, SpatBQR outperforms the grid-cell-wise calibration approach.
UnivBQR is consistently beaten for all quantiles and lead times (Fig. \ref{fig:QSSlead}c).\\
QSS varies with lead year and quantile.
Against CLIM, the skill for $p=0.5$ and $p=0.75$ shows small values $<1$\% for all lead years.
Simultaneously, the uncertainty is large, so that none of the positive skill is significant. 
However, the skill for $p=0.99$ increases towards larger lead times to values up to $3\%$. 
This shows a potential advantage of SpatBQR for extreme quantiles at larger lead times, as it outperforms the climatology despite the low predictability.
A part of the increasing skill with lead time may be attributed to the correct depiction of the global warming trend.\\
Against RAW, the skill dependency on lead year likewise shows different behavior by quantile (Fig. \ref{fig:QSSlead}b).
For the central quantiles $p=0.5$ and $p=0.75$, the skill is significantly positive around 5\% for lead year 1 and then decreases towards 0\%.
For $p=0.99$, QSS starts around 10\% for lead year 1 and then increases reaching strong values around 20\% for lead year 10.
However, the high relative skill in later lead years can also be caused by the skill decrease with lead time in RAW.
RAW decreases with lead time despite the global warming trend.
This false trend is entirely caused by the model drift, which is successfully removed by SpatBQR.\\
Against UnivBQR, a similar pattern is found (Fig. \ref{fig:QSSlead}c). 
While the skill is positive for $p=0.5$ and $p=0.75$, it fails to be significant. 
For $p=0.99$, SpatBQR shows stronger and significantly positive skill.
With increasing lead year, QSS against UnivBQR follows an U-shape, with higher values for lead year 1 and again for lead years 9--10.
In summary, SpatBQR shows stronger skill for longer lead times and more extreme quantiles.\\
As SpatBQR has high skill for $p=0.99$, we inspect the spatial distribution of the skill against CLIM, aggregated over all lead years and start years in Fig. \ref{fig:QSS99Map}. 
The overall skill values are small, with SpatBQR and CLIM performing very similarly over most grid cells over land (Fig. \ref{fig:QSS99Map}b). 
This consistently similar performance likely arises from the quantile offset used in SpatBQR.
Positive skill is found over the ocean, with some land areas also being significantly positive.\\
Therefore, we inspect the aggregated skill over predefined subregions.
First, we investigate the impact of the physical effects on daily maximum temperature over ocean and land.
Second, we analyze the effect of the selection of training grid cells by evaluating QSS on training grid cells and interpolated grid cells alone (\ref{Sec:DataPreprocessing}).
Fig. \ref{fig:QSSsubsets} shows the QSS against RAW (a--c) and CLIM (d--f) for the subsets for the three investigated quantiles.
The performance on the training and interpolated grid cells is very similar. 
Additionally, the performance on both training and interpolated subsets is similar to the performance on the complete domain, suggesting that the selection of the training subset does not systematically bias the model estimation.
The skill difference between ocean and land grid cells is more relevant.
QSS is always significantly higher over ocean grid cells, indicating that quantile calibration is more successful.
This could be caused by the smaller variability of maximum temperature over the ocean, which intrinsically leads to a higher predictability.

\subsection{Calibrating quantiles with a parametric model}
\label{Sec:Results:DeFoReSt}
\begin{figure}[ht]
    \centering
    \includegraphics{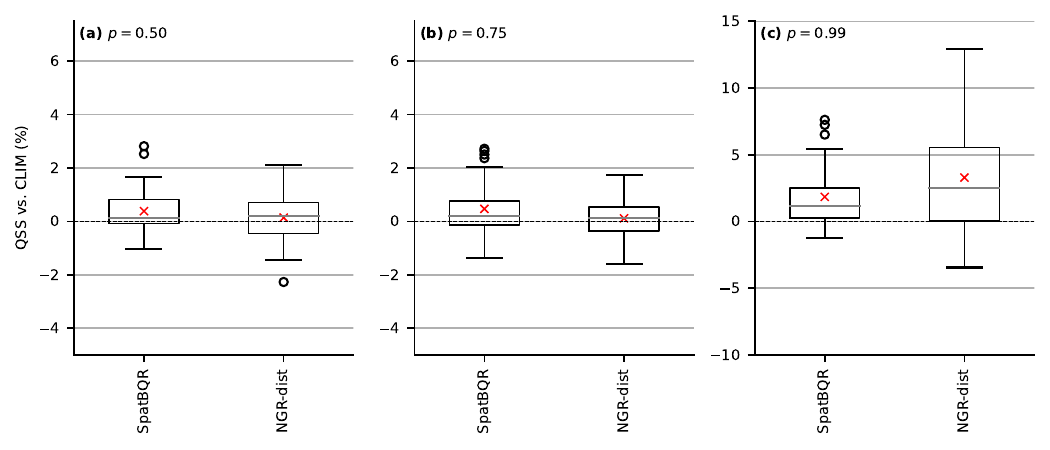}
    \caption{Spatial mean quantile skill score (QSS) of SpatBQR and NGR-dist against CLIM for a) $p=0.5$, b) $p=0.75$, and c) $p=0.99$. Boxplots as in Fig. \ref{fig:QSSsubsets}.}
    \label{fig:QSSDeFoReSt}
\end{figure}

While QR is a non-parametric method, it is also possible to derive quantile forecasts from parametric models.
One parametric model that can be adapted to quantile calibration is the decadal forecast recalibration strategy \citep[DeFoReSt][]{Pasternack18,Pasternack21}.
This method expands nonhomogeneous Gaussian regression \citep[NGR,][]{Messner16, Wilks18} by including correction coefficients that depend on lead time $\tau$ and start time $t$.  
The ensemble is assumed to follow a Gaussian distribution. 
Based on the predicted ensemble mean and spread, the distribution parameters are corrected as
\begin{align}
    \mu_\mathrm{Cal}(t,\tau)&=\alpha(t,\tau)+\beta(t,\tau)\mu_\mathrm{ens}(t,\tau),\\
    \ln{(\sigma^2_\mathrm{Cal}(t,\tau))}&=\gamma(t,\tau) + \delta(t,\tau)\sigma_\mathrm{ens}^2(t,\tau).
\end{align}
The four coefficients $\alpha(t,\tau)$, $\beta(t,\tau)$, $\gamma(t,\tau)$ and $\delta(t,\tau)$, are modeled using a polynomial approach as in \citet{Gangsto13}, arriving at Eq. (\ref{Eq:DriftModelAlpha}).
During model fitting, the selection of the polynomial degree is achieved by gradient boosting \citep{Messner17}.\\
In the default setting, DeFoReSt is applied to annual ensemble forecasts representing temporal averages or calculated indices \citep{Pasternack21}.
When treated as a climate index, monthly quantiles can thereby directly be calibrated with DeFoReSt. 
However, as high quantiles are not well sampled inside one observed month, a direct quantile calibration requires further adaptations.
To adapt NGR to be able to calibrate higher monthly quantiles, we use daily ensemble forecasts and pool them over each month into one large ensemble as in \ref{Sec:ReferenceModels}. 
The NGR model is then trained by comparing this large ensemble against all observations in each month.
Quantile forecasts are obtained from the calibrated Gaussian distribution function.
We refer to this method as NGR-dist.\\
In Fig. \ref{fig:QSSDeFoReSt}, QSS against CLIM is shown for NGR-dist and SpatBQR.
The two methods perform similar for all three shown quantiles.
For $p=0.99$, it appears that NGR-dist performs better than SpatBQR, although it is a local model.
However, it remains open whether NGR-dist shows a similarly strong performance for climate variables that deviate strongly from a Gaussian distribution.
A full assessment of parametric quantile calibration is beyond the scope of this work.

\section{Discussion}\label{Sec:Discussion}

One major limitation to this study is the low predictability of the decadal climate.
This is exemplified by the comparatively strong skill of the climatological quantile alone. 
Neither the raw forecast nor the postprocessing schemes are able to consistently outperform the climatology. 
As statistical models require extensive computations for model estimation and prediction, more complex statistical model have a poor cost-benefit ratio.
However, as the statistical techniques work in many contexts, this ratio may improve in scenarios with higher predictability, such as seasonal climate forecasts.\\
Another limitation arises from the spatial subset for the estimation of SpatBQR.
In a gridded data set, the covariance length $l$ is difficult to estimate.
The random alignment of grid cells was therefore chosen in this study to better sample different distance classes to improve the estimation of $l$.
However, as the selection is random, the selected grid cells may not be  representative for the domain or the underlying spatial process. 
Although the training subset did not appear to influence the model skill in \ref{Sec:Results:Skill}, it could be useful to investigate an improved selection of the training subset.\\
A potential shortcoming in the model formulation of SpatBQR is the spatially constant scale parameter in Eq. (\ref{Eq:ALD_scale}).
As the scale parameter does not directly influence the quantile point forecasts \citep[e.g.][]{Yu01}, we selected a simple model to reduce computations.
Additionally, the ALD is a mathematical artifact that arises from the optimization of the quantile loss and therefore does not necessarily provide an exact quantile coverage \citep{Lum12}.
However, the ALD-scale estimation in UnivBQR showed a land-sea divide with larger scales over land and smaller scales over the ocean.
This land-sea divide would suggest a spatially adaptive scale to provide a better approximation of the uncertainty on the quantile forecasts \citep[][]{Castillo23}.\\
Lastly, in this work we use only one GRF for the linear drift correction although the other coefficients can be modelled in space as well.
The number of GRFs used to create spatial coefficients and relative contribution to the overall calibrated forecast arises as a tradeoff between spatial adaptivity and overfit to the training data. 
Even with only one GRF, the GRF does not have a strong impact for all hindcast experiments.
This is likely also an effect of the low predictability which makes the inference of the spatial processes difficult.
Including spatial coefficients for the higher order drift polynomials may introduce more overfitting and reduce predictive skill.
Additionally, a more complex covariance model inside the GRF could potentially elicit more fine-grained spatial structures.

\section{Conclusion}\label{Sec:Conclusions}

With the current study, we address shortcomings for extremes in the calibration of decadal climate predictions.
Extreme forecasts are an essential part of climate information, that is frequently requested by stakeholders.
This information can be provided as easily interpretable point forecast by reporting quantiles. 
Quantile forecasts can be calibrated skillfully and free of distributional assumptions using quantile regression.
However, whether stakeholders can actually make decisions based on quantile information, remains to be investigated.\\
We found that extreme forecasts can benefit from tailored postprocessing methods.
While central quantiles show a very similar model drift and prediction skill, extreme quantiles significantly differ from the mean. 
Nevertheless, the calibration for extreme quantiles is effective and has even higher relative skill than the calibration of more central quantiles.
Therefore, extreme quantiles benefit particularly from using quantile regression.\\
Additionally, we analyzed the benefit of modelling the spatial structure of the drift directly inside a hierarchical statistical model.
The spatial structure of the drift correction within this hierarchical model is represented by a Gaussian random field.
The spatial model revealed the following results:
First, pooling grid cells greatly increases the skill of the calibrated forecast for individual grid cells. 
Second, while spatial adaptivity is beneficial for calibration, it only provides an added value in scenarios with high predictability. 
And third, using grid-cell wise calibration is strongly discouraged, as it produces an overfit to the training data and therefore performs poorly on unseen data, such as the future predictions.\\
However, some open topics remain.
An interesting follow up to this work could be the parametric model discussed in \ref{Sec:Results:DeFoReSt}.
Although working on grid-cell level, this model showed high skill.
Therefore, its spatially expansion may be of interest.
However, for parametric models, the distribution has to be adapted to the calibrated variable, which may be complex, e.g. for precipitation.
Another possible improvement concerns the estimation of SpatBQR.
Using MCMC is computation extensive.
Operational application requires retraining SpatBQR multiple times for each post-processed variable, each quantile and each initialization year.
The long time consumed by retraining the model may be shortened considerably by using amortized Bayesian inference instead of MCMC \citep[e.g.][]{SainsburyDale24, ZammitMangion25, Richards26}.
In amortized Bayesian inference, the model fitting is performed approximately by a fast neural network, e.g. a neural Bayes estimator \citep{SainsburyDale24, SainsburyDale25}.
This way, the model estimation is significantly more efficient for operational use.

\section*{Author Contributions}

Philipp Ertz: conceptualization, methodology, software, formal analysis, investigation, data curation, visualization, writing – original draft.

Petra Friederichs: conceptualization, funding acquisition, supervision, writing – review \& editing.

\section*{Acknowledgements}

The authors thank Jorge Castillo-Mateo for helpful comments and suggestions during the 12th International Conference on Spatio-Temporal Modelling (METMA XII) in Zaragoza, Spain.

\section*{Funding}
This work was conducted within the project 'Coming Decade' and was funded by the German Ministry of Research, Technology and Space (BMFTR) under grant number 01LP2327F.

\section*{Conflict of Interest}
The authors declare that they have no conflict of interest.

\section*{Data Availability Statement}

The analyzed data were obtained from Coming Decade Evaluation System (CODES) under https://codes.dkrz.de/ at the German Climate Computing Center (DKRZ). 
The ERA5 data are publicly available from the Copernicus Climate Data Store https://cds.climate.copernicus.eu/datasets/reanalysis-era5-single-levels. 
The MPI-ESM-1.2-LR hindcast data can be downloaded from the German weather service at https://esgf-data.dwd.de/. 
Preprocessed hindcast and reanalysis data sets are available on request.

\section*{Code Availability Statement}

The model code used in this study is publicly available from github under SpatBQR\_for\_decadals (\url{https://github.com/phertz97/SpatBQR_for_decadals.git}). The repository will be updated to reflect the final version of the model code upon acceptance of the manuscript.



\clearpage

\bibliographystyle{abbrvnat}
\bibliography{references}


\clearpage

\appendix

\section{Drift and Trend parameterization}
\label{A:DriftTrendModel}
\begin{figure}[htbp]
    \centering
    \includegraphics{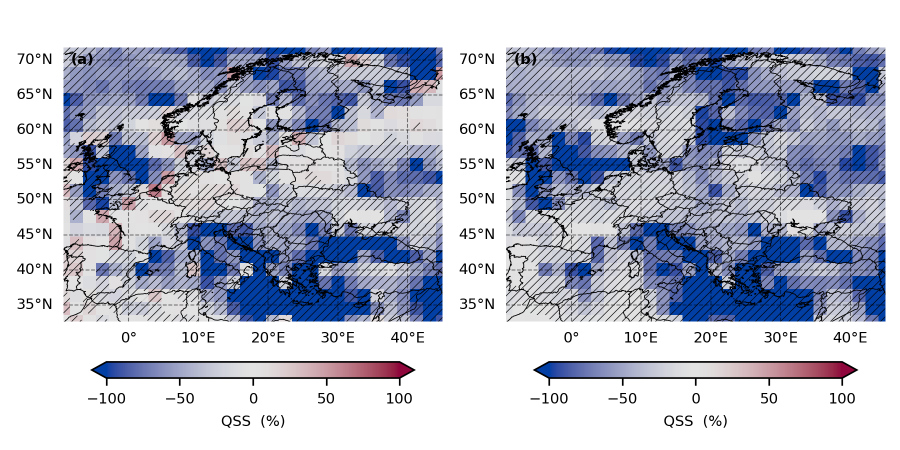}
    \caption{As Fig. \ref{fig:QSS99Map}, but for SpatBQR with a linear initialization year dependence against a) RAW and b) the original SpatBQR.}
    \label{fig:QSSTrend}
\end{figure}

Some works, e.g. \citet{Kruschke16} and \citet{Pasternack18}, include a dependency on the initialization time $t$, i.e. a trend model. The parametrization
\begin{equation}
\label{Eq:DriftTrendModel}
    \alpha\left(t,\tau\right)=\sum_{l=0}^3\left(a_{2l}+a_{2l+1}t\right)P_l\left(\tau\right).
\end{equation}
with a linear dependency on the start year and a third order polynomial dependence on the lead year was proposed by \citet{Kruschke16} and adopted for the operational calibration strategy at the DWD by \citet{Pasternack18}. 
As the general circulation model is initialized in different modes of long scale climate variability and the response to outside forcing may differ from the real climate, the model drift depends on initialization year \citep{Kharin12}.
But wether this start year dependency is linear for all variables, is unclear.\\
In the following, we evaluate SpatBQR using a linear initialization year dependence as in Eq. \ref{Eq:DriftTrendModel}.
The temporally aggregated QSS is shown in Fig. \ref{fig:QSSTrend} for the $0.99$-quantile. 
Fig. \ref{fig:QSSTrend}a shows the skill of SpatBQR including the linear trend model against the raw forecast and Fig. \ref{fig:QSSTrend} shows the same against the original SpatBQR version, as proposed in \ref{Sec:DriftModel}.
A naive application of SpatBQR including the start year dependency in cross-validation (Fig. \ref{fig:CVscheme}), gives rise to overfitting with respect to $t$. 
The start year $t$ and the lead year $\tau$ together construct the target year $t_\mathrm{obs}=t+\tau$. 
If the predictability is low, the model skill is mainly defined by the external forcing, which is the same for each target year $t_\mathrm{obs}$.
In this case, the signal is mostly contained in $t_\mathrm{obs}$, making the start year and lead year predictor variables collinear. 
This collinearity leads to an overfit and has an adverse effect for the out-of-sample predictive skill.
The result is observed directly in Fig. \ref{fig:QSSTrend}, as SpatBQR-trend only outperforms the raw forecast at some coastal grid cells and is decisively outperformed by the original SpatBQR without trend. 
Therefore, we removed the initialization year dependency entirely and proceeded as in \ref{Sec:DriftModel}.


\AppendixFigureSetup{A}

\section{Spatial interpolation of the coefficient fields}
\label{A:Kriging}
For the spatial interpolation, we build on the strategy from \citet{Ertz25}.
The GRF is conditionally simulated at the unseen grid cells $\vec{s}_l, l=1,\ldots,N_\mathrm{s}$ for all draws inside the posterior sample of the the covariance parameters.
This way, we obtain a sample of representations at the new locations. 
The GRF at the unseen grid cells is conditioned on the estimated representations at the training locations $\vec{r}_i, i=1,\ldots,N_\mathrm{r}$.
This conditional simulation generates a multivariate Gaussian distribution for the spatial process at the prediction locations.
As in \citet{Ertz25}, we write the joint distribution of $\vec{\vartheta}_\mathrm{r}$ and the predictions $\vec{\vartheta}_\mathrm{s} = \mu^{j}/\varsigma^{j}(\vec{s}_1, \ldots,\vec{s}_{N_\mathrm{s}})$ as
\begin{equation}
    \label{Eq:KrigingDistr}
    \binom{\vec{\vartheta}_\mathrm{s}} {\vec{\vartheta}_\mathrm{r}} \sim \mathcal{N} \left[ \binom{\vec{\alpha}_\mathrm{\vartheta}}{\vec{\alpha}_\mathrm{\vartheta}}, 
    \begin{pmatrix}
        \boldsymbol{\mathrm{\Sigma}}_\mathrm{s} & \boldsymbol{\mathrm{\Sigma}}_\mathrm{sr}\\
        \boldsymbol{\mathrm{\Sigma}}_\mathrm{rs} & \boldsymbol{\mathrm{\Sigma}}_\mathrm{r}
    \end{pmatrix} \right].
\end{equation}
The covariance matrices $\boldsymbol{\mathrm{\Sigma}}_\mathrm{r}$, $\boldsymbol{\mathrm{\Sigma}}_\mathrm{s}$, and $\boldsymbol{\mathrm{\Sigma}}_\mathrm{rs}$ are evaluated using Eq.~(\ref{Eq:ExponentialCovariane}) and  the posterior distributions for $\sigma$, $l$ and $\tau^2$.
$\boldsymbol{\mathrm{\Sigma}}_\mathrm{r}$ is the covariance matrix at the training grid cells, $\boldsymbol{\mathrm{\Sigma}}_\mathrm{s}$ the covariance at the unseen grid cells and $\boldsymbol{\mathrm{\Sigma}}_\mathrm{rs}=\left(\boldsymbol{\mathrm{\Sigma}}_\mathrm{sr}\right)^T$ represents the cross-covariance matrix between training grid cells and unseen grid cells.
The expectation value at the new locations are obtained by by the kriging estimate given as \citep{Stein99}
\begin{equation}
 \vec{\vartheta}_\mathrm{s|r}= \vec{\alpha}_\mathrm{\vartheta} + \boldsymbol{\mathrm{\Sigma}}_\mathrm{sr}\boldsymbol{\mathrm{\Sigma}}_\mathrm{r}^{-1} (\vec{\vartheta}_\mathrm{r}- \vec{\alpha}_{\mathrm{\vartheta},0}),
\end{equation}
using GRF mean of $\vec\alpha\equiv\vec0$.
The primary aim of SpatBQR is not a skillful interpolation of the coefficient fields, but well-calibrated quantile point forecasts. 
As pointed out by \citet{Kleiber11}, a fully Bayesian approach using complete posterior distributions does not necessarily improve the skill for point forecasts. 
Hence, we use simple kriging instead of sampling from the full conditional multivariate normal distribution. 
As the interpolation is repeated for all posterior draws, we retain some uncertainty, although the conditional covariance matrix is ignored.\\
A challenge for the conditional simulation of GRFs is the large size of gridded data sets. 
As we want to fit the model in cross-validation and want to perform posterior predictive model checking, we decided to use an iterative conditional sampling strategy as in \citet{Ertz25}. 
For the iterative sampling strategy, the large spatial field is split into smaller subsets that are drawn sequentially. 
In each iteration, the distribution is conditioned on the GRF representations from the training locations and on the representations from the previous draw. 
The resulting local distributions are sufficiently close to the full conditional simulation but significantly speed up the computation.
Different to \citet{Ertz25}, we do not use regular spatial blocks, but assign the grid cells randomly into subsets of $N_\mathrm{sub}$. 
The last subset is smaller than the rest, if the total number of interpolation points is not divisible by $N_\mathrm{sub}$.
$N_\mathrm{sub}=100$ resulted as a sweet point that optimizes the tradeoff between the overhead produced by the iteration and the gain in sampling speed by the smaller dimensionality of the multivariate normal distribution.



\end{document}